\documentclass[10pt]{article}

\usepackage{amsmath,amsthm,amssymb,url}
\usepackage{fullpage}
\usepackage[colorlinks=true,linkcolor=blue,citecolor=blue,urlcolor=blue]{hyperref}

\def\phi{\varphi}

\newtheorem{lemma}{Lemma}
\newtheorem{theorem}{Theorem}
\theoremstyle{remark}
\newtheorem{remark}{Remark}
\newtheorem{definition}{Definition}

\newcommand{\R}{\mathbb{R}}
\newcommand{\EQ}{\mathrm{EQ}}
\newcommand{\DISJ}{\mathrm{DISJ}}
\newcommand{\GT}{\mathrm{GT}}
\newcommand{\IP}{\mathrm{IP}}
\newcommand{\Dhd}{D^{\mathrm{hd}}_a}
\newcommand{\ssent}[1]{\mathtt{s}_{#1}}
\newcommand{\rrecv}[1]{\mathtt{r}_{#1}}
\renewcommand{\le}{\leqslant}\renewcommand{\ge}{\geqslant}

\title{\vspace{-2.0em}Tight Half-Duplex Communication Bounds with Adversary}
\author{Mikhail Dektiarev}
\date{\vspace{-2.2em}}

\begin{document}
\maketitle

\begin{abstract}
Half-duplex communication complexity with adversary was defined in [Hoover, K., Impagliazzo, R., Mihajlin, I., Smal, A.~V., Half-Duplex Communication Complexity, ISAAC 2018]. Half-duplex communication protocols generalize classical protocols defined by Andrew Yao in [Yao, A.~C.-C., Some Complexity Questions Related to Distributive Computing (Preliminary Report), STOC 1979]. We introduce \emph{ordered fooling sets} and prove that a function of half-duplex communication complexity with adversary~$d$ has no ordered fooling set larger than~$2^d$. Consequently, the half-duplex communication complexity with adversary of the $n$-bit equality ($\EQ_n$), disjointness ($\DISJ_n$), and greater-than ($\GT_n$) functions is $n + 1$ for all $n \ge 1$, improving the previously known $n/\log_2 2.5$ lower bounds for $\EQ_n$ and $\DISJ_n$.
\end{abstract}

\section{Introduction and Model}

In half-duplex communication~\cite{hims}, generalizing Yao's classical model~\cite{kn,yao}, Alice (holding $x \in X$) and Bob (holding $y \in Y$) compute $f(x, y)$ over a walkie-talkie channel. In each round, each player independently chooses to \emph{send~$0$}, \emph{send~$1$}, or \emph{receive}, giving three types of rounds:
\begin{itemize}\setlength{\itemsep}{1pt}\setlength{\parskip}{0pt}\setlength{\topsep}{3pt}
\item \emph{Normal round:} one player sends a bit~$p$ and the other receives~$p$.
\item \emph{Spent round:} both players send bits, and both messages are lost.
\item \emph{Silent round:} both players receive; in the \emph{adversary} model, an adversary delivers arbitrary (possibly distinct) bits $p, q \in \{0, 1\}$ to Alice and Bob.
\end{itemize}

Formally~\cite{hims}, let $E = \{\ssent{0}, \ssent{1}, \rrecv{0}, \rrecv{1}\}$ be the events ``sent~$0$/$1$'' and ``received~$0$/$1$''. A \emph{half-duplex protocol} for $f : X \times Y \to Z$ is a pair of finite rooted trees $(T_A, T_B)$ with leaves labeled by elements of~$Z$, where each internal node has four outgoing edges labeled by the elements of~$E$ and an action function from $X$ (in~$T_A$) or $Y$ (in~$T_B$) to $\{\text{send } 0, \text{send } 1, \text{receive}\}$. On $(x, y)$, tokens start at the roots and follow $(\ssent{p}, \rrecv{p})$ or $(\rrecv{q}, \ssent{q})$ in normal rounds, $(\ssent{p}, \ssent{q})$ in spent rounds, and $(\rrecv{p}, \rrecv{q})$ for adversary-chosen $p, q$ in silent rounds. The protocol \emph{computes}~$f$ if for all $(x, y)$ and adversary choices both tokens reach leaves simultaneously with label $f(x, y)$; $\Dhd(f) = \min \max(\operatorname{depth}(T_A), \operatorname{depth}(T_B))$ over all such protocols computing~$f$.

Let $D(f)$ denote the classical deterministic communication complexity of~$f$~\cite{kn,yao}. In the \emph{silence} and \emph{zero} variants of~\cite{hims} (where silent rounds deliver a silence symbol or~$0$), Equality ($\EQ_n$) and Disjointness ($\DISJ_n$) can be computed strictly faster than classically~\cite{dissu,hims}. In the adversary model, although $\Dhd(f) < D(f)$ is possible~\cite{dv25}, we have $\frac{1}{2}D(f) \le \Dhd(f) \le D(f)$~\cite{hims}, and the best previously known lower bounds were $\Dhd(\EQ_n) \ge n/\log_2 2.5$~\cite{hims} and $\Dhd(\DISJ_n) \ge n/\log_2 2.5$~\cite{dissu}. Here we give a short linear-algebraic proof of the exact bound $n + 1$ for $\EQ_n$, $\DISJ_n$, and Greater-Than ($\GT_n$). Independently, Kuptsov~\cite{kuptsov} obtained the same $n + 1$ bounds via a related rank argument (and separated weak and strong adversaries).

\section{Ordered Fooling Sets and Lower Bounds}

\begin{definition}
An \emph{ordered fooling set} of size~$m$ for $f : X \times Y \to Z$ is a sequence of pairs $((x_1, y_1), \dots, (x_m, y_m))$ in $X \times Y$ such that for all $1 \le i < j \le m$, the three values $f(x_i, y_i)$, $f(x_j, y_j)$, and $f(x_i, y_j)$ are not all equal.
\end{definition}

\begin{lemma}\label{lem:fooling}
If $\Dhd(f) \le d$, then every ordered fooling set for~$f$ has size at most~$2^d$.
\end{lemma}

\begin{proof}
Let $(T_A, T_B)$ compute~$f$ in depth at most~$d$. If $d = 0$, $f$ is constant and the bound~$2^0$ is trivial; assume $d \ge 1$. Without loss of generality every leaf has depth~$d$: replace any leaf at depth $k < d$ with label~$z$ by a complete depth-$(d - k)$ subtree whose internal nodes always choose ``send~$0$'' and whose leaves carry label~$z$ ($d - k$ spent rounds).

Let $((x_1, y_1), \dots, (x_m, y_m))$ be an ordered fooling set. For each~$i$, fix one valid execution on $(x_i, y_i)$ (e.g., with the adversary always delivering~$0$), yielding $a_i = (a_{i,1}, \dots, a_{i,d}),\, b_i = (b_{i,1}, \dots, b_{i,d}) \in E^d$. Call $(e, e') \in E^2$ \emph{consistent} if $(e, e') \notin \{(\ssent{0}, \rrecv{1}), (\ssent{1}, \rrecv{0}), (\rrecv{0}, \ssent{1}), (\rrecv{1}, \ssent{0})\}$, and call $(c, c') \in E^d \times E^d$ \emph{consistent} if $(c_k, c'_k)$ is consistent for all $k = 1, \dots, d$. Clearly $(a_i, b_i)$ is consistent for every~$i$.

We claim that $(a_i, b_j)$ is \emph{not} consistent whenever $1 \le i < j \le m$. Suppose otherwise. By induction on $k = 0, \dots, d$, on input $(x_i, y_j)$ some adversary choices drive Alice and Bob along $(a_{i,1}, \dots, a_{i,k})$ and $(b_{j,1}, \dots, b_{j,k})$: the base case $k = 0$ is trivial, and in round $k \ge 1$, Alice is at the same node of $T_A$ with input~$x_i$ as in the fixed execution on $(x_i, y_i)$ and performs the same action (likewise Bob on $(x_j, y_j)$); spent rounds yield $(a_{i,k}, b_{j,k})$, normal rounds do so by consistency, and in silent rounds ($a_{i,k} = \rrecv{p}$, $b_{j,k} = \rrecv{q}$) the adversary delivers $p$ to Alice and $q$ to Bob. After $d$ rounds, Alice reaches the leaf from the fixed execution on $(x_i, y_i)$ (labeled $f(x_i, y_i)$) and Bob reaches the leaf from $(x_j, y_j)$ (labeled $f(x_j, y_j)$). Correctness on $(x_i, y_j)$ forces $f(x_i, y_i) = f(x_i, y_j) = f(x_j, y_j)$, contradicting the ordered fooling set property.

Define $\phi : E \to \R^2$ by
\[
\phi(\ssent{0}) = (1, 0), \qquad \phi(\ssent{1}) = (1, 1), \qquad \phi(\rrecv{0}) = (1, -1), \qquad \phi(\rrecv{1}) = (0, 1).
\]
Direct inspection shows $\langle \phi(e), \phi(e') \rangle = 0$ iff $(e, e')$ is inconsistent (consistent pairs yield $-1$, $1$, or~$2$). Map each $c = (c_1, \dots, c_d) \in E^d$ to $v(c) = \phi(c_1) \otimes \dots \otimes \phi(c_d) \in (\R^2)^{\otimes d}$. Under the standard inner product on $(\R^2)^{\otimes d}$, $\langle v(c), v(c') \rangle = \prod_{k=1}^d \langle \phi(c_k), \phi(c'_k) \rangle$ is non-zero iff $(c, c')$ is consistent. Hence the $m \times m$ matrix $M$ with entries $M_{i,j} = \langle v(a_i), v(b_j) \rangle$ has $M_{i,i} \ne 0$ for all~$i$ and $M_{i,j} = 0$ for all $i < j$. Thus $v(a_1), \dots, v(a_m)$ are linearly independent: if $\sum_{i=1}^m \lambda_i v(a_i) = 0$ had a non-zero coefficient and $j$ were maximal with $\lambda_j \ne 0$, then $0 = \langle \sum_{i=1}^m \lambda_i v(a_i), v(b_j) \rangle = \lambda_j M_{j,j} \ne 0$. Since $\dim((\R^2)^{\otimes d}) = 2^d$, we get $m \le 2^d$.
\end{proof}

\begin{theorem}
For $n \ge 1$, $\EQ_n(x, y) = [x = y]$, $\DISJ_n(x, y) = [\forall t,\, x_t y_t = 0]$, and $\GT_n(x, y) = [x > y]$ (as integers in $\{0, \dots, 2^n - 1\}$) on $\{0, 1\}^n \times \{0, 1\}^n$ satisfy $\Dhd(\EQ_n) = \Dhd(\DISJ_n) = \Dhd(\GT_n) = n + 1$.
\end{theorem}

\begin{proof}
For Boolean $f$ on $\{0, 1\}^n \times \{0, 1\}^n$, $\Dhd(f) \le D(f) \le n + 1$ (Alice sends~$x$ and Bob replies with $f(x, y)$). For $d = \Dhd(f)$, Lemma~\ref{lem:fooling} and an ordered fooling set of size $2^n + 1$ give $2^d \ge 2^n + 1$, so $d \ge n + 1$:
\begin{itemize}\setlength{\itemsep}{1pt}\setlength{\parskip}{0pt}\setlength{\topsep}{2pt}
\item $\EQ_n$: enumerate $\{0,1\}^n$ arbitrarily as $x_1, \dots, x_{2^n}$ and take $((x_1, x_1), \dots, (x_{2^n}, x_{2^n}), (0^n, 1^n))$. For $i < j \le 2^n$, $\EQ_n(x_i, x_i) = \EQ_n(x_j, x_j) = 1 \ne 0 = \EQ_n(x_i, x_j)$, and $\EQ_n(0^n, 1^n) = 0 \ne 1$.
\item $\DISJ_n$: order $\{0,1\}^n$ reverse-lexicographically as $x_1 >_{\mathrm{lex}} \dots >_{\mathrm{lex}} x_{2^n}$; with bitwise complement $y_i = \bar{x}_i$, take $((x_1, y_1), \dots, (x_{2^n}, y_{2^n}), (1^n, 1^n))$. For $i < j \le 2^n$, $\DISJ_n(x_i, y_i) = \DISJ_n(x_j, y_j) = 1$, while at the first coordinate~$t$ where $x_i, x_j$ differ, $x_{i,t} = y_{j,t} = 1$, giving $\DISJ_n(x_i, y_j) = 0$; also $\DISJ_n(1^n, 1^n) = 0$.
\item $\GT_n$: take $((2^n - 1, 2^n - 1), \dots, (0, 0), (1, 0))$. For $i < j \le 2^n$, the $i$-th and $j$-th pairs $(u, u), (v, v)$ satisfy $u > v$, so $\GT_n(u, u) = \GT_n(v, v) = 0 \ne 1 = \GT_n(u, v)$, and $\GT_n(1, 0) = 1 \ne 0$. \qedhere
\end{itemize}
\end{proof}

\begin{remark}
Lemma~\ref{lem:fooling} extends verbatim to partial functions (when all $(x_i, y_i), (x_j, y_j), (x_i, y_j)$ are defined) and to local protocols~\cite{dv25}. Ordering is essential: an unordered fooling set yields only $M_{i,j} M_{j,i} = 0$ ($i \ne j$), hence $\operatorname{rank}(M) \ge \sqrt{m}$ and $d \ge \frac{1}{2}\log_2 m$. For $\IP_n(x, y) = \sum_{t=1}^n x_t y_t \bmod 2$, every ordered fooling set has size at most $2n + 1$ (by $\mathbb{F}_2$-rank), so Lemma~\ref{lem:fooling} does not give a linear lower bound for $\IP_n$.
\end{remark}

\paragraph{Acknowledgments.}
During the preparation of this paper, Claude~Fable~5.2 and Gemini~4~Neon assisted with writing, editing, and checking references; the author verified all proofs and references and takes full responsibility for the content.

\end{document}